\documentclass[letterpaper,journal]{IEEEtran}
\usepackage{amsmath,amsfonts,amssymb}
\usepackage{bm}
\providecommand{\mathbit}[1]{\bm{#1}}
\usepackage{graphicx}
\usepackage{algorithm}
\usepackage{algpseudocode}
\usepackage{cite}
\usepackage{url}
\usepackage{microtype}
\begin{document}
	
	\title{Robust Wideband Anti-Jamming With Movable Antennas}

        \author{Jiaqi Xiong,
    Jiangbo Si,~\IEEEmembership{Senior Member,~IEEE},
    Jiale Bai,

    Zan Li,~\IEEEmembership{Fellow,~IEEE},
    and Naofal Al-Dhahir,~\IEEEmembership{Fellow,~IEEE}%
    \thanks{\textit{Corresponding author: Jiangbo Si.}}%
    \thanks{Jiaqi Xiong, Jiangbo Si, and Zan Li are with the
    State Key Laboratory of Integrated Services Networks
    and the School of Telecommunications Engineering,
    Xidian University, Xi'an 710071, China
    (e-mail: 25011110748@xidian.edu.cn;
    jbsi@xidian.edu.cn; zanli@xidian.edu.cn).}%
    \thanks{Jiale Bai is with the School of Cyber Engineering,
    Xidian University, Xi'an 710126, China
    (e-mail: baijiale@xidian.edu.cn).}%
    \thanks{Naofal Al-Dhahir is with the Department of Electrical
    and Computer Engineering, The University of Texas at Dallas,
    Richardson, TX 75080, USA
    (e-mail: aldhahir@utdallas.edu).}%
    }

	\maketitle
\begingroup\footnotesize\noindent This work has been submitted to the IEEE for possible publication. Copyright may be transferred without notice, after which this version may no longer be accessible.\par\endgroup\medskip

 	\begin{abstract}
    In wideband multipath channels, frequency-dependent interference
    and jamming-path direction-of-arrival (DOA) errors complicate
    antenna position optimization for movable-antenna (MA) receivers.
    A geometry optimized at one frequency may provide insufficient
    interference suppression elsewhere in the band.
    We propose a robust MA-aided receiver design that jointly
    optimizes a common antenna geometry and frequency-specific
    receive combiners. The objective is to maximize the minimum
    output signal-to-interference-plus-noise ratio (SINR) over
    sampled frequencies and joint DOA error scenarios.
    For a fixed geometry, the robust combining problems are
    separable across frequencies. To reduce the computational
    cost of position optimization, we develop a certified
    active-frequency optimization (CAFO) algorithm.
    CAFO uses per-frequency primal--dual bounds to screen
    frequencies and full-band bounds to certify sufficient
    decrease at trial geometries. Simulations show that full-band
    position optimization improves the mean worst-case output
    SINR compared with center-frequency position optimization.
    CAFO substantially reduces design time relative to
    all-frequency sequential quadratic programming while
    achieving comparable worst-case output SINR.
\end{abstract}

\section{Introduction}

Sixth-generation (6G) and future wireless networks are expected to provide reliable, high-rate broadband access to a growing number of devices with limited time and frequency resources. In the uplink, a base station (BS) equipped with multiple antennas can separate users transmitting on the same time-frequency resources by exploiting differences in their spatial responses. This enables multiuser multiple-input multiple-output (MU-MIMO) reception. Adding antenna elements provides more spatial degrees of freedom for signal separation, but in a fully digital array it also requires more radio-frequency chains and increases the baseband processing load, raising hardware cost and power consumption~\cite{irshad2026wideband}. Spatial filtering is one approach to jamming mitigation in wireless networks~\cite{pirayesh2022survey}. With a fixed number of antenna elements, the receiver can adapt its combining weights to suppress interference~\cite{frost1972algorithm}. Examples include jamming-resistant receivers for the massive MIMO uplink~\cite{do2018jamming} and direction-based jamming detection and suppression in millimeter-wave massive MIMO networks~\cite{bagherinejad2021direction}.However, if the desired signal and the interference have similar spatial responses at a fixed array, combining weights that attenuate the interference may also attenuate the desired signal.

Movable antennas (MAs) allow the receiver to adjust the array geometry to the propagation and interference conditions while keeping the number of elements fixed~\cite{zhu2024opportunities,zhu2026tutorial}. Each element can move within a limited region. Moving an element changes the phase of each propagation path at that element and hence the spatial responses of the desired signal and the interference~\cite{zhu2024model,ning2025architectures}. Related approaches include fluid antenna systems (FASs), which select among receive ports to exploit differences in fading across positions~\cite{wong2021fluid,wong2022fama}, and reconfigurable intelligent surfaces (RISs), which modify the propagation channel by adjusting the surface response~\cite{irshad2026wideband}. For an MA receiver, a geometry that makes the desired signal and the interference easier to distinguish allows the combiner to suppress interference more effectively. Selecting such a geometry requires comparing reception performance across candidate positions. In model-based designs, this comparison depends on the channel state information (CSI) available to the receiver.

\subsection{Related Work}

Under perfect CSI, antenna positioning has been studied for both narrowband and wideband MA systems. In the narrowband setting, Ma et al. characterized the MIMO channel capacity achievable by optimizing the antenna positions~\cite{ma2024capacity}. Joint design of antenna positions and beamforming weights has also been used to preserve array gain in a desired direction while placing nulls in undesired directions~\cite{zhu2023null}, and to form multiple beams~\cite{ma2024multibeam}. For multiuser uplink reception, Xiao et al. jointly optimized the BS antenna positions, receive combining weights, and user transmit powers to maximize the minimum achievable rate among users~\cite{xiao2024uplink}. In wideband systems, all subcarriers share the same antenna positions, so position optimization must account for the channel responses across subcarriers. Zhu et al. jointly optimized the transmit and receive antenna positions and the subcarrier power allocation to maximize the achievable rate over a frequency-selective channel~\cite{zhu2024wideband}. For a multiuser MISO-OFDM downlink, Zheng et al. jointly optimized the antenna positions shared by all subcarriers and the transmit beamformers on individual subcarriers to maximize the average rate~\cite{zheng2026ofdm}.

When the CSI required for antenna positioning is imperfect, existing studies have taken two main approaches. The first is to estimate the channel and use the estimate to select antenna positions. In MA systems, measurements at a few positions can be used to estimate multipath parameters and reconstruct the channel at other candidate positions~\cite{ma2023cs,xiao2024cs}. In wideband systems, this reconstruction also covers the frequency response across subcarriers~\cite{xiao2026widebandcs}. For example, Dong et al. used the reconstructed channel response across frequencies and positions to select receive ports in a wideband FAS, with the aim of maximizing the channel gain of the weakest subcarrier~\cite{dong2026wbfasspatial}. The second approach is to account explicitly for CSI uncertainty when optimizing antenna positions. Ma et al. considered both norm-bounded and random CSI errors in antenna position optimization for a MISO system~\cite{ma2025robust}, and Ni et al. incorporated angular uncertainty into resource allocation for a multiuser downlink~\cite{ni2026angular}. 

Two studies more closely related to our work considered jamming suppression at MA receivers. Su et al. used a neural network to select antenna positions from imperfect estimates of the jamming directions of arrival (DOAs) and applied zero-forcing combining at the selected positions~\cite{su2026jamming}. Chen et al. considered unknown jamming channels and used the sample covariance of the signals received at the current antenna positions to update the positions and compute the minimum variance distortionless response (MVDR) combining weights~\cite{chen2026ptrso}. Both studies used narrowband array models. For a wideband receiver, it remains unclear how to select a common array geometry that supports effective jamming suppression across frequencies when the DOAs of the jamming paths are uncertain.

\subsection{Motivations and Contributions}
In wideband reception, signals arriving along different paths from the same jammer add coherently at the array. Differences in path delays make their relative phases vary with frequency. Errors in the path DOAs also affect the spatial phase predicted for each path when an antenna moves. A geometry that yields a low residual interference level at one frequency under the estimated DOAs may therefore provide weaker suppression at the actual DOAs or at another frequency. Although the receiver can adjust the combining weights separately at each frequency, all frequencies share the same physical array. Moving an element to improve suppression at one frequency may thus make reception at another frequency more sensitive to DOA errors. We consider bounded errors in the jamming-path DOAs and jointly design the antenna positions and per-frequency receive combiners to maximize the worst-case output signal-to-interference-plus-noise ratio (SINR) over the sampled frequencies and admissible combinations of path DOAs.The main contributions of this work are as follows.

\begin{itemize}
    \item We formulate a robust wideband MA reception problem for a single jammer with multiple coherent propagation paths. At each frequency, the jamming channel model accounts for both the phase differences due to path delays and the spatial phase of each path, which depends on its DOA and the antenna positions. With unit gain on the desired channel and the same desired-signal power at all frequencies, maximizing the worst-case output SINR is equivalent to minimizing the worst-case output interference-plus-noise power. For a given array geometry, the robust combining problems can then be solved independently across frequencies. The largest of their optimal values determines the full-band cost of that geometry.

    \item We develop CAFO, an antenna position optimization algorithm that uses per-frequency primal and dual bounds. As the antennas move, the frequency that determines the full-band cost can change. Solving the robust combining problem to high accuracy at every frequency for each trial geometry is therefore costly. For a finite set of DOA design scenarios, we construct an upper bound from a feasible combiner and a lower bound from a dual feasible solution at each frequency. If the upper bound at one frequency is below the lower bound at another, the former cannot determine the full-band cost at that geometry. CAFO uses this condition to select the frequencies that require accurate inner solves. We also derive a sufficient condition for accepting a position update by comparing the full-band upper bound at the trial geometry with the full-band lower bound at the current geometry. When this condition holds, the update reduces the full-band cost even if the inner combining problems are solved inexactly.

    \item We conduct extensive simulations to evaluate the proposed MA-aided robust wideband reception scheme. The results show that optimizing the antenna positions improves worst-case reception performance across the band compared with a fixed array. For a representative bandwidth, full-band position optimization improves the mean worst-case output SINR by approximately 3.7 dB over center-frequency position optimization. When the jamming-path DOAs are imperfectly estimated, explicitly accounting for DOA uncertainty mitigates the performance loss associated with using only the nominal DOAs. Compared with all-frequency SQP, CAFO reduces the median design time by approximately $64.5\%$, with only a 0.04 dB difference in median worst-case output SINR. Overall, the proposed scheme improves reception reliability in wideband environments with uncertain jamming DOAs while reducing the computational effort and time required for receiver design.
\end{itemize}

The remainder of this paper is organized as follows. Section~II presents the wideband multipath system model and the jamming-path DOA uncertainty model. Section~III formulates the joint antenna positioning and receive combining problem and develops the CAFO algorithm. Section~IV evaluates the proposed design through numerical simulations. Section~V concludes the paper.

\emph{Notation:} Boldface lowercase and uppercase letters denote vectors and matrices, respectively.
The superscripts $(\cdot)^{\mathsf T}$ and $(\cdot)^{\mathrm H}$ represent transpose and conjugate transpose, respectively.
The symbols $\|\cdot\|_2$, $\mathbb R$, and $\mathbb C$ denote the Euclidean norm, the set of real numbers, and the set of complex numbers, respectively.

	\section{System Model}\label{sec:system_model}
	This section introduces the considered wideband MA-aided anti-jamming reception system, as illustrated in Fig.~\ref{fig:system_model}.
    The frequency-selective multipath channel model, jammer DOA uncertainty, and worst-case reception performance metric are then presented.

	\subsection{Wideband Receiver With Movable Antennas}\label{subsec:receiver}
	
\begin{figure*}[!t]
		\centering
		\includegraphics[width=0.9\textwidth]{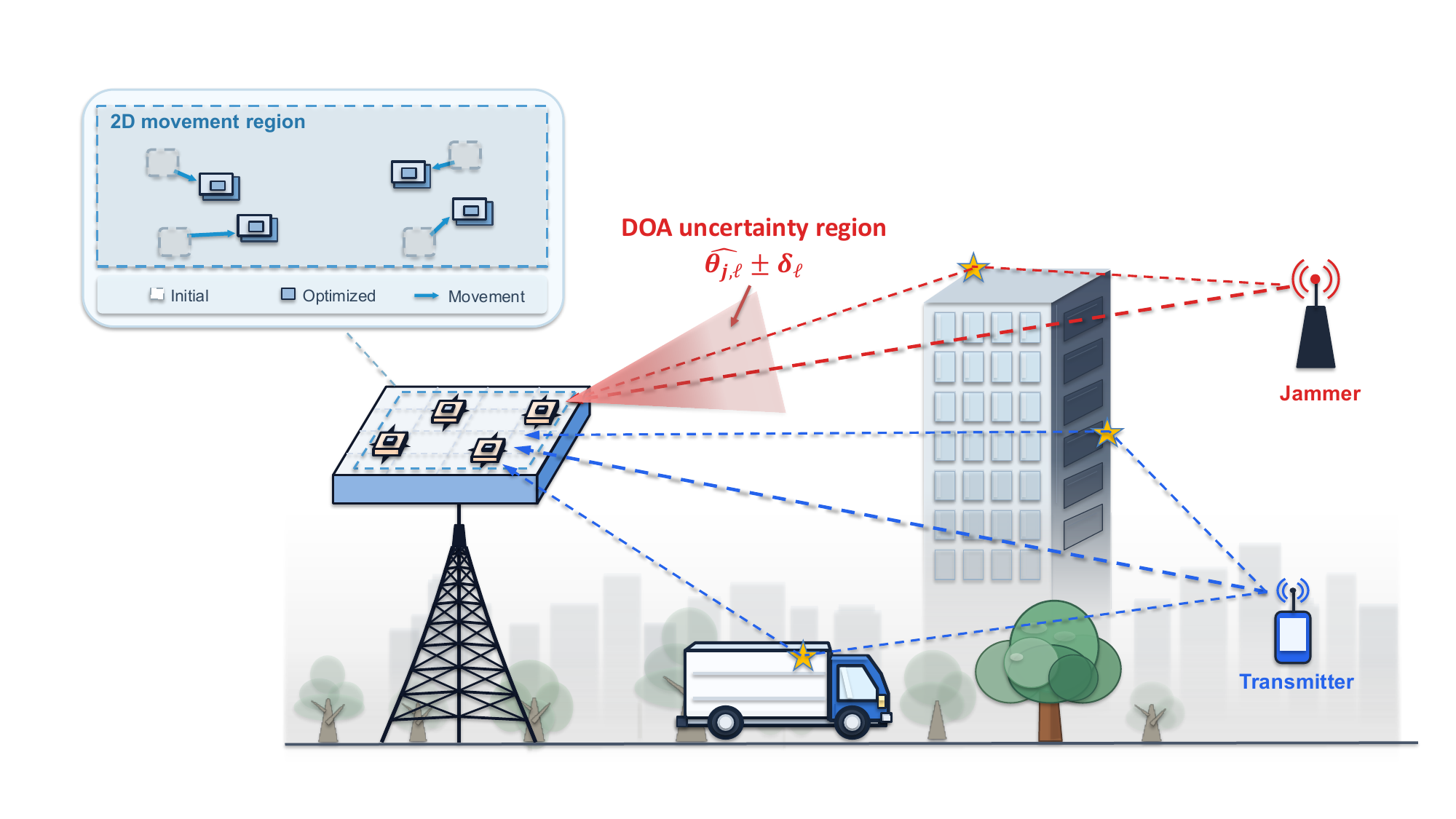}
		\caption{System model of the considered wideband MA-aided anti-jamming system under jammer DOA uncertainty. }
		\label{fig:system_model}
	\end{figure*}

    In this paper, we consider a wideband anti-jamming reception system with movable antennas (MAs), as shown in Fig.~\ref{fig:system_model}. The system consists of one transmitter, one jammer, and a receiver equipped with $M$ MAs. The transmitter transmits a single data stream, while the jammer transmits a jamming signal. Both signals arrive at the receiver via multiple propagation paths. The buildings and vehicles in the figure represent scatterers.

    Since the jammer and the receiver are noncooperative, the receiver does not have direct access to the exact DOAs of the jamming paths. Although these DOAs can be estimated from the received signals, the estimated values may differ from their actual values. We therefore assume that the DOA of each jamming path lies within a bounded interval around its estimated value.

    To suppress interference, the receive MAs can be independently moved within a two-dimensional region. The receiver adopts a fully digital architecture. Once determined, the antenna positions remain fixed during the reception interval and are shared across the entire operating band. Digital combining weights are designed separately for each frequency.

	Let $\mathbit p_m=[x_m,y_m]^{\mathsf T}\in\mathbb R^2$ be the position
	of MA $m$, and let $\mathbit P=[\mathbit p_1,\ldots,\mathbit p_M]^{\mathsf T}
	\in\mathbb R^{M\times2}$ collect the antenna coordinates. The feasible
	position set is
	\begin{equation}\label{eq:position_set}
		\begin{aligned}
			\mathcal P=\big\{\mathbit P:\;&\mathbit p_m\in\mathcal R,\ \forall m,\\
			&\|\mathbit p_m-\mathbit p_n\|_2\ge d_{\min},\ \forall m<n\big\},
		\end{aligned}
	\end{equation}
	where $\mathcal R=[-A/2,A/2]\times[-A/2,A/2]$ is a square
	movement region with side length $A$ and $d_{\min}$ is the minimum
	inter-element spacing.

    Let $f_c$ and $B$ denote the center frequency
    and operating bandwidth, respectively. The
    wideband channel is characterized over the
    continuous frequency interval
    $[f_c-B/2,f_c+B/2]$.
    For numerical evaluation, we consider $K$
    uniformly spaced frequency samples, given by
    \begin{equation}
        f_k=f_c-\frac{B}{2}
        +\frac{(k-1)B}{K-1},
        \quad k=1,\ldots,K.
    \end{equation}

	Under a far-field
	plane-wave model, the steering vector is
	\begin{equation}\label{eq:steering}
		\mathbit a(f,\theta;\mathbit P)
		=\left[\exp\!\left(\mathrm{j}\frac{2\pi f}{c}
		\mathbit p_m^{\mathrm T}\mathbit u(\theta)\right)\right]_{m=1}^{M},
	\end{equation}
	where $c$ is the propagation speed and
	$\mathbit u(\theta)=[\cos\theta,\sin\theta]^{\mathrm T}$.
	We consider azimuthal DOA uncertainty, with the elevation angles assumed to be fixed.
	
	\subsection{Frequency-Selective Multipath Channels}\label{subsec:channels}
	Both the desired signal and the jamming signal experience coherent multipath propagation. For $q\in\{s,j\}$, let $L_q$ denote the
	number of paths, and let $\alpha_{q,\ell}$, $\tau_{q,\ell}$, and
	$\theta_{q,\ell}$ be the complex gain, propagation delay, and
	azimuth of path $\ell$, respectively. At frequency $f_k$, the
	corresponding channel vector is
	\begin{equation}\label{eq:wideband_channel}
		\begin{aligned}
			\mathbit h_{q,k}(\mathbit P)
			=\sum_{\ell=1}^{L_q}&\alpha_{q,\ell}
			\exp\!\left[-\mathrm{j}2\pi(f_k-f_c)\tau_{q,\ell}\right]\\[-1pt]
			&\times\mathbit a(f_k,\theta_{q,\ell};\mathbit P).
		\end{aligned}
	\end{equation}
	The phase at the center frequency associated with each propagation
	delay is absorbed into $\alpha_{q,\ell}$. 
	
	The desired-signal CSI is assumed known,whereas the DOAs of the jammer's multipath components are imperfectly estimated. Specifically, the actual DOA of the $\ell$-th jamming path is modeled as
	\begin{equation}\label{eq:doa_errors}
		\theta_{j,\ell}=\widehat{\theta}_{j,\ell}+\delta_\ell,
		\qquad |\delta_\ell|\leq\Delta,\quad \ell=1,\ldots,L_j,
	\end{equation}
	where $\widehat{\theta}_{j,\ell}$ and $\delta_\ell$ denote the nominal DOA and its estimation error, respectively. The remaining jammer channel parameters are assumed known to isolate the impact of DOA estimation errors. Let $\mathbit\delta=[\delta_1,\ldots,\delta_{L_j}]^{\mathsf T}$
denote the joint DOA error vector. The uncertainty set is given by
	\begin{equation}\label{eq:uncertainty_set}
		\mathcal U(\Delta)=\left\{\mathbit\delta\in\mathbb R^{L_j}:
		|\delta_\ell|\leq\Delta,\ \forall\ell\right\}.
	\end{equation}
	
	The DOA error of each jamming path is shared across all frequency samples.
	
	\subsection{Received Signal and Worst-Case SINR}\label{subsec:sinr}
	At the $k$-th sampled frequency, the received vector is modeled as
	\begin{equation}\label{eq:received_signal}
		\begin{aligned}
			\mathbit y_k={}&\sqrt{P_s}\,\mathbit h_{s,k}(\mathbit P)s_k\\
			&+\sqrt{P_j}\,\mathbit h_{j,k}(\mathbit P,\mathbit\delta)j_k
			+\mathbit n_k,
		\end{aligned}
	\end{equation}
	Here, $P_s$ and $P_j$ denote the desired-signal and jammer powers, respectively. The source signals $s_k$ and $j_k$ are assumed to be uncorrelated with unit power, and the additive noise follows $\mathbit n_k\sim\mathcal{CN}(\mathbit 0,\sigma^2\mathbit I_M)$.
	
	Let $\mathbit w_k\in\mathbb C^M$ be the receive combining vector
	at frequency $f_k$. The output $z_k=\mathbit w_k^{\mathrm H}\mathbit y_k$
	has SINR
	\begin{equation}\label{eq:sinr}
		\gamma_k(\mathbit P,\mathbit w_k,\mathbit\delta)=
		\frac{P_s\big|\mathbit w_k^{\mathrm H}\mathbit h_{s,k}(\mathbit P)\big|^2}
		{P_j\big|\mathbit w_k^{\mathrm H}\mathbit h_{j,k}(\mathbit P,\mathbit\delta)\big|^2
			+\sigma^2\|\mathbit w_k\|_2^2}.
	\end{equation}
	We impose the distortionless-response normalization
	\begin{equation}\label{eq:distortionless}
		\mathbit w_k^{\mathrm H}\mathbit h_{s,k}(\mathbit P)=1,
		\quad k=1,\ldots,K,
	\end{equation}
	so that the desired-signal output power is $P_s$. The sampled-band
	worst-case SINR is then defined as
	\begin{equation}\label{eq:joint_worst_sinr}
		\gamma_{\mathrm{wc}}\big(\mathbit P,\{\mathbit w_k\}\big)
		=\min_{\substack{1\le k\le K\\\mathbit\delta\in\mathcal U(\Delta)}}
		\gamma_k(\mathbit P,\mathbit w_k,\mathbit\delta).
	\end{equation}
	
	The next section formulates the joint optimization of the common MA geometry \(\mathbit P\) and the frequency-dependent combining vectors \(\{\mathbit w_k\}_{k=1}^{K}\).

	\section{Robust Wideband MA Design}\label{sec:robust_design}

    \subsection{Problem Formulation and Challenges}
    \label{subsec:problem_formulation}

    Based on the system model in Section II, we
    jointly optimize the common MA positions and
    frequency-dependent receive combining vectors
    to maximize the worst-case SINR over the
    operating band and the bounded jammer DOA
    uncertainty set. The resulting problem is
    formulated as
    \begin{equation}
    \begin{aligned}
    \max_{\mathbit P,\{\mathbit w_k\}}
    \quad&
    \min_{\substack{1\le k\le K\\
    \boldsymbol\delta\in\mathcal U(\Delta)}}
    \gamma_k(\mathbit P,\mathbit w_k,
    \boldsymbol\delta)\\
    \mathrm{s.t.}\quad&
    \mathbit P\in\mathcal P,\\
    &
    \mathbit w_k^{\mathrm H}
    \mathbit h_{s,k}(\mathbit P)=1,
    \quad \forall k.
    \end{aligned}
    \label{prob:original_robust_design}
    \end{equation}
    Here, all frequency samples share the same
    MA geometry $\mathbit P$, whereas each
    frequency sample employs an independently
    designed combining vector $\mathbit w_k$.

    Under the distortionless response constraint,
    the desired-signal output power is fixed
    at $P_s$. Define the interference-plus-noise
    covariance matrix and the corresponding
    output power as
    \begin{equation}
    \begin{aligned}
    \mathbit R_k(\mathbit P,\boldsymbol\delta)
    ={}&
    P_j\mathbit h_{j,k}(\mathbit P,\boldsymbol\delta)
    \mathbit h_{j,k}^{\mathrm H}
    (\mathbit P,\boldsymbol\delta)
    +\sigma^2\mathbit I,\\
    J_k(\mathbit P,\mathbit w_k,\boldsymbol\delta)
    ={}&
    \mathbit w_k^{\mathrm H}
    \mathbit R_k(\mathbit P,\boldsymbol\delta)
    \mathbit w_k.
    \end{aligned}
    \label{eq:robust_output_power}
    \end{equation}
    Accordingly, the SINR can be expressed as
    $\gamma_k=P_s/J_k$. Since $P_s$ is
    constant and $J_k>0$, maximizing the
    worst-case SINR is equivalent to minimizing
    the maximum interference-plus-noise output
    power. Problem \eqref{prob:original_robust_design}
    can therefore be equivalently rewritten as
    \begin{equation}
    \begin{aligned}
    \min_{\mathbit P,\{\mathbit w_k\}}
    \quad&
    \max_{\substack{1\le k\le K\\
    \boldsymbol\delta\in\mathcal U(\Delta)}}
    J_k(\mathbit P,\mathbit w_k,
    \boldsymbol\delta)\\
    \mathrm{s.t.}\quad&
    \mathbit P\in\mathcal P,\\
    &
    \mathbit w_k^{\mathrm H}
    \mathbit h_{s,k}(\mathbit P)=1,
    \quad \forall k.
    \end{aligned}
    \label{prob:robust_power_minimization}
    \end{equation}

    Despite the equivalent reformulation, the resulting
    problem remains challenging. First, the continuous
    joint DOA uncertainty requires worst-case interference
    evaluation. Second, the common MA geometry affects
    the frequency-dependent desired and jamming channels,
    leading to competing position sensitivities across
    the operating band. Third, the minimum inter-element
    spacing constraints introduce nonconvexity, while
    changes in the worst-case frequency and DOA realization
    may lead to a nonsmooth objective.

    Moreover, each MA position update generally requires
    repeated robust combining optimization across all
    frequency samples, resulting in substantial computational
    overhead during iterative position optimization.
    These challenges motivate a structural reformulation
    that exploits frequency-wise separability and the
    dual structure of robust combining.

\subsection{Structural Problem Reformulation}
\label{subsec:structural_reformulation}

To make the continuous DOA uncertainty tractable,
we introduce a finite set of joint DOA-error
scenarios
$\mathcal D=\{\boldsymbol\delta^{(i)}\}_{i=1}^{N_d}
\subset\mathcal U(\Delta)$.
Each scenario specifies the DOA errors of all
jamming paths and is shared across frequency
samples. Defining
$\mathbit R_{k,i}(\mathbit P)
=\mathbit R_k(\mathbit P,\boldsymbol\delta^{(i)})$
and
$J_{k,i}(\mathbit P,\mathbit w_k)
=\mathbit w_k^{\mathrm H}
\mathbit R_{k,i}(\mathbit P)\mathbit w_k$,
we obtain the finite-scenario approximation
of \eqref{prob:robust_power_minimization}:
\begin{equation}
\begin{aligned}
\min_{\mathbit P,\{\mathbit w_k\}}\quad&
\max_{\substack{1\le k\le K\\1\le i\le N_d}}
J_{k,i}(\mathbit P,\mathbit w_k)\\
\mathrm{s.t.}\quad&
\mathbit P\in\mathcal P,\\
&
\mathbit w_k^{\mathrm H}
\mathbit h_{s,k}(\mathbit P)=1,\quad\forall k.
\end{aligned}
\label{prob:scenario_design}
\end{equation}
The scenario discretization approximates the
continuous uncertainty set; the subsequent
reformulations are exact for the resulting
finite-scenario problem.

Although all frequencies share the same MA
positions, their combining constraints are
independent for a fixed $\mathbit P$.
Let
$\mathcal W_k(\mathbit P)
=\{\mathbit w_k:
\mathbit w_k^{\mathrm H}
\mathbit h_{s,k}(\mathbit P)=1\}$
and define the optimal robust output power
at frequency $f_k$ as
\begin{equation}
v_k(\mathbit P)
=
\min_{\mathbit w_k\in\mathcal W_k(\mathbit P)}
\max_{1\le i\le N_d}
J_{k,i}(\mathbit P,\mathbit w_k).
\label{eq:frequency_value_function}
\end{equation}
The independence of the combining variables
across frequency samples yields
\begin{equation}
\begin{aligned}
&\min_{\{\mathbit w_k\in\mathcal W_k(\mathbit P)\}}
\max_{k,i}J_{k,i}(\mathbit P,\mathbit w_k)\\
&\qquad=\max_{1\le k\le K}v_k(\mathbit P).
\end{aligned}
\label{eq:frequency_decomposition}
\end{equation}
The proof is provided in Appendix A.
Thus, the combining vectors can be optimized
separately across frequencies for any fixed
MA geometry.

It remains to evaluate $v_k(\mathbit P)$,
which involves competing worst-case DOA
scenarios. For a fixed $\mathbit P$, the
single-frequency problem admits the convex
epigraph formulation
\begin{equation}
\begin{aligned}
\min_{\mathbit w_k,t_k}\quad&t_k\\
\mathrm{s.t.}\quad&
\mathbit w_k^{\mathrm H}
\mathbit R_{k,i}(\mathbit P)
\mathbit w_k\le t_k,\quad\forall i,\\
&
\mathbit w_k^{\mathrm H}
\mathbit h_{s,k}(\mathbit P)=1.
\end{aligned}
\label{prob:robust_combining}
\end{equation}
Since $\mathbit R_{k,i}(\mathbit P)
\succ\mathbit 0$ and Slater's condition
holds whenever
$\mathbit h_{s,k}(\mathbit P)\neq\mathbit 0$,
strong duality applies.

Introducing the scenario multipliers
$\mathbit q_k$ gives
\begin{equation}
\begin{aligned}
\mathcal Q
&=\left\{\mathbit q_k\in\mathbb R_+^{N_d}:
\sum_{i=1}^{N_d}q_{k,i}=1\right\},\\
\mathbit R_k(\mathbit P,\mathbit q_k)
&=\sum_{i=1}^{N_d}
q_{k,i}\mathbit R_{k,i}(\mathbit P).
\end{aligned}
\label{eq:dual_simplex}
\end{equation}
For any $\mathbit q_k\in\mathcal Q$,
the corresponding weighted combining
problem has the MVDR solution
\begin{equation}
\mathbit w_k(\mathbit P,\mathbit q_k)
=
\frac{\mathbit R_k^{-1}\mathbit h_{s,k}}
{\mathbit h_{s,k}^{\mathrm H}
\mathbit R_k^{-1}\mathbit h_{s,k}},
\label{eq:robust_mvdr_solution}
\end{equation}
where the arguments of $\mathbit R_k$
and $\mathbit h_{s,k}$ are omitted
for compactness. Its optimal value is
\begin{equation}
\phi_k(\mathbit P,\mathbit q_k)
=
\frac{1}{
\mathbit h_{s,k}^{\mathrm H}
\mathbit R_k^{-1}\mathbit h_{s,k}
}.
\label{eq:dual_closed_form}
\end{equation}
Consequently, strong duality gives
\begin{equation}
v_k(\mathbit P)
=
\max_{\mathbit q_k\in\mathcal Q}
\phi_k(\mathbit P,\mathbit q_k).
\label{eq:robust_dual_equivalence}
\end{equation}
An optimal combining vector is recovered
by substituting an optimal dual solution
$\mathbit q_k^\star$ into
\eqref{eq:robust_mvdr_solution}.
The detailed proof, including the KKT
optimality conditions, is given in Appendix B.

Combining the frequency-wise decomposition
and the strong-duality reformulation,
the finite-scenario problem reduces to
\begin{equation}
\begin{aligned}
\min_{\mathbit P\in\mathcal P}\quad&
V(\mathbit P),\\
V(\mathbit P)
={}&
\max_{1\le k\le K}
\max_{\mathbit q_k\in\mathcal Q}
\phi_k(\mathbit P,\mathbit q_k).
\end{aligned}
\label{prob:position_only}
\end{equation}

This reformulation eliminates the explicit
combining variables while preserving their
optimal robust response for each fixed
MA geometry. Nevertheless, the resulting
position optimization remains nonconvex
and potentially nonsmooth due to the
geometric constraints and the switching
of worst-case frequencies and dual solutions.
Moreover, repeated robust combining
optimization across all frequency samples
incurs substantial computational overhead
during iterative position updates.

\subsection{Proposed Certified Active-Frequency Optimization Algorithm}
\label{subsec:proposed_algorithm}

The main challenge in wideband MA reception arises from
the shared antenna geometry and the worst-frequency
performance criterion. A position update affects the
robust reception performance across all frequencies
and may shift the full-band bottleneck. Position
optimization must therefore improve the current
bottleneck while identifying newly emerging ones.

Conventional all-frequency SQP evaluates each trial
geometry by solving the robust combining problems
at all frequencies. This approach accounts for
cross-frequency bottleneck migration but requires
repeated inner optimizations during line search.
However, only a subset of frequencies may determine
the current worst-case objective. Reducing unnecessary inner solves without overlooking potential bottlenecks is therefore essential for computational efficiency.

The accuracy of these inner solutions also affects
outer position updates. Conventional SQP evaluates
trial geometries using numerical inner solutions
and applies the Armijo line-search criterion.
Inexact inner optimization may overestimate the
trial objective. The analysis in
Appendix~\ref{app:cafo_certification} shows that
the numerical Armijo condition depends on the
difference between inner optimization errors at
the current and trial geometries. A larger error
at the trial geometry makes the acceptance condition
more restrictive and may cause conservative rejection
of a trial satisfying the exact sufficient-decrease
condition. Thus, inner optimization affects both
the computational cost and the reliability of
outer position updates.

To address these challenges, we propose a certified
active-frequency optimization (CAFO) algorithm with two
complementary mechanisms. The first is
\emph{efficient frequency screening}, which uses
primal--dual bounds to identify frequencies that may
determine the worst-case objective at the current geometry.
The working set is constructed at the beginning of each
outer iteration, reducing unnecessary inner refinement
and position-gradient evaluations.

The second mechanism is \emph{reliable position updates}.
It uses a lower bound at the current geometry and an upper
bound at a trial geometry to guarantee sufficient decrease
for accepted updates despite inexact inner solutions.
All sampled frequencies participate in the trial acceptance
test. During backtracking, the working set and the search
direction remain fixed; refining a trial-frequency
subproblem updates its bounds and feasible combiner
without rebuilding the position-update QP.

\subsubsection{Efficient Frequency Screening}

Let $\mathbit{x}=\operatorname{vec}(\mathbit{P})/\lambda_c\in
\mathbb{R}^{2M}$, where $\lambda_c=c/f_c$. For each frequency,
consider a dual-feasible vector $\bar{\mathbit{q}}_k\in\mathcal{Q}$
and a distortionless combiner
$\bar{\mathbit{w}}_k\in\mathcal{W}_k(\mathbit{x})$. Define
\begin{equation}
\begin{aligned}
L_k(\mathbit{x})
&\triangleq\phi_k(\mathbit{x},\bar{\mathbit{q}}_k)
\le v_k(\mathbit{x}),\\
U_k(\mathbit{x})
&\triangleq\max_{1\le i\le N_d}
\bar{\mathbit{w}}_k^{\mathrm H}
\mathbit{R}_{k,i}(\mathbit{x})\bar{\mathbit{w}}_k
\ge v_k(\mathbit{x}).
\end{aligned}
\label{eq:cafo_primal_dual_bounds}
\end{equation}
These bounds require only feasible primal and dual variables.
A cached dual vector remains feasible after an MA position update
because $\mathcal{Q}$ is geometry-independent; a cached combiner
can be normalized to meet the new distortionless constraint.
Thus, bounds can be updated without fully resolving every inner problem.

Set $L(\mathbit{x})=\max_k L_k(\mathbit{x})$ and
$U(\mathbit{x})=\max_k U_k(\mathbit{x})$. Since
$L(\mathbit{x})\le V(\mathbit{x})\le U(\mathbit{x})$,
\begin{equation}
U_k(\mathbit{x})<L(\mathbit{x})
\quad\Longrightarrow\quad
k\notin\arg\max_j v_j(\mathbit{x}).
\label{eq:cafo_safe_screen}
\end{equation}

According to Proposition 1, frequencies satisfying
\eqref{eq:cafo_safe_screen} can be safely excluded
from the current worst-frequency set.
The proof is provided in Appendix~\ref{app:cafo_certification}.

We maintain the working frequency set
\begin{equation}
\mathcal{A}_t=\left\{k:\;
U_k(\mathbit{x}^{(t)})\ge
L(\mathbit{x}^{(t)})-\epsilon_t\right\},
\quad\epsilon_t\ge0.
\label{eq:cafo_active_set}
\end{equation}
It contains all current worst frequencies and retains additional
near-bottleneck candidates. Inner solutions are selectively refined
when tighter bounds or position sensitivities are needed.

\subsubsection{Reliable Position Updates}

Let $\mathbit{x}_m$ denote the normalized position of antenna $m$,
with coordinates $x_{m,d}=p_{m,d}/\lambda_c$, and let $\mathbit{x}$
stack the $M$ normalized positions. The steering coefficient
$a_m(f_k,\theta;\mathbit{x})$ is evaluated at the physical
position $\lambda_c\mathbit{x}_m$.

For a fixed feasible dual vector $\mathbit{q}_k$, the function
$\phi_k(\mathbit{x},\mathbit{q}_k)$ is differentiable when
$\mathbit{h}_{s,k}(\mathbit{x})\ne\mathbit{0}$. Its derivative
with respect to coordinate $x_r$ is
\begin{equation}
\begin{aligned}
\frac{\partial\phi_k}{\partial x_r}
={}&\mathbit{w}_k^{\mathrm H}
\frac{\partial\mathbit{R}_k}{\partial x_r}\mathbit{w}_k\\
&-2\phi_k\operatorname{Re}\!\left\{
\mathbit{w}_k^{\mathrm H}
\frac{\partial\mathbit{h}_{s,k}}{\partial x_r}\right\},
\end{aligned}
\label{eq:da_position_sensitivity}
\end{equation}
where $\mathbit{w}_k$ is the MVDR solution in
\eqref{eq:robust_mvdr_solution} for the same $\mathbit{q}_k$.
The steering derivative is
\begin{equation}
\frac{\partial a_m(f_k,\theta;\mathbit{x})}{\partial x_{m,d}}
=\mathrm{j}2\pi\frac{f_k}{f_c}
u_d(\theta)a_m(f_k,\theta;\mathbit{x}).
\label{eq:da_steering_derivative}
\end{equation}
The channel and covariance derivatives follow by the chain rule.

At the current accepted position $\mathbit{x}^{(t)}$, let
$\widehat{\mathbit{q}}_{k,t}$ be a refined dual-feasible vector
for $k\in\mathcal{A}_t$. Define
$\ell_{k,t}=\phi_k(\mathbit{x}^{(t)},\widehat{\mathbit{q}}_{k,t})$
and
$\mathbit{g}_{k,t}=\nabla_{\mathbit{x}}
\phi_k(\mathbit{x}^{(t)},\widehat{\mathbit{q}}_{k,t})$.
These quantities define local first-order models with the dual
vectors held fixed. The search direction $\mathbit{d}_t$ is
obtained by solving
\begin{equation}
\begin{aligned}
\min_{\mathbit{d},\eta}\quad&
\eta+\frac{\mu_t}{2}\|\mathbit{d}\|_2^2\\
\mathrm{s.t.}\quad&
\ell_{k,t}+\mathbit{g}_{k,t}^{\mathrm T}\mathbit{d}\le\eta,
\quad k\in\mathcal{A}_t,\\
&\mathbit{x}^{(t)}+\mathbit{d}\in\mathcal{X}_{\mathrm{box}},\\
&\|\mathbit{d}\|_\infty\le\rho_t,\\
&2(\mathbit{r}_{mn}^{(t)})^{\mathrm T}
(\mathbit{d}_m-\mathbit{d}_n)\\
&\quad\ge\bar d_{\min}^{\,2}-\|\mathbit{r}_{mn}^{(t)}\|_2^2,
\quad m<n,
\end{aligned}
\label{prob:cafo_position_qp}
\end{equation}
where $\mathbit{r}_{mn}^{(t)}=
\mathbit{x}_m^{(t)}-\mathbit{x}_n^{(t)}$,
$\bar d_{\min}=d_{\min}/\lambda_c$, and
$\mathcal{X}_{\mathrm{box}}=
[-A/(2\lambda_c),A/(2\lambda_c)]^{2M}$.
The linearized spacing constraints give an inner approximation
of the feasible set. Starting from a feasible position, the
scaled step $\alpha\mathbit{d}_t$ preserves the box and spacing
constraints for $0\le\alpha\le1$.

Define the local model
$m_t(\mathbit{d})=\max_{k\in\mathcal{A}_t}
\{\ell_{k,t}+\mathbit{g}_{k,t}^{\mathrm T}\mathbit{d}\}$
and the predicted reduction
$\Delta_t=m_t(\mathbit{0})-m_t(\mathbit{d}_t)$.
For $\Delta_t>0$, CAFO evaluates the trial position
$\mathbit{x}^{+}=\mathbit{x}^{(t)}+\alpha\mathbit{d}_t$
and evaluates bounds at all $K$ frequencies. The working set
$\mathcal{A}_t$ and direction $\mathbit{d}_t$ stay fixed
during backtracking. A frequency outside $\mathcal{A}_t$ can
therefore influence acceptance through its trial bounds.
The working set is formed anew at the start of the next
outer iteration.

In all-frequency SQP, the numerical Armijo comparison depends
on the difference between the inner-solver errors at the current
and trial positions, as shown in
Appendix~\ref{app:cafo_certification}-C. For a given numerical
acceptance threshold, an inexact trial evaluation can exceed
that threshold even when another feasible combiner bank yields
an upper bound below it.

CAFO instead uses a lower bound at the current position and an
upper bound at the trial position. Specifically, define
$L_t=L(\mathbit{x}^{(t)})$, $U_+=U(\mathbit{x}^{+})$, and
$L_+=L(\mathbit{x}^{+})$, where $L$ and $U$ are the full-band
objective bounds. The sufficient-decrease test is
\begin{equation}
U_+\le T_t(\alpha),\qquad
T_t(\alpha)=L_t-c_a\alpha\Delta_t,\qquad 0<c_a<1.
\label{eq:cafo_certified_acceptance}
\end{equation}
Writing $V_t=V(\mathbit{x}^{(t)})$ and
$V_+=V(\mathbit{x}^{+})$, the test is equivalent to
\begin{equation}
V_t-V_+
\ge c_a\alpha\Delta_t
  +\underbrace{(V_t-L_t)}_{\text{current lower-bound gap}}
  +\underbrace{(U_+-V_+)}_{\text{trial upper-bound gap}}.
\end{equation}
Both gaps are nonnegative, so an accepted step decreases the
objective by at least $c_a\alpha\Delta_t$. The two gaps
determine how much additional decrease is needed for
certification. Refining the feasible trial combiners can
reduce the trial upper-bound gap by lowering $U_+$.

If $L_+>T_t(\alpha)$, the trial cannot satisfy the certified
acceptance condition and is rejected. If
$L_+\le T_t(\alpha)<U_+$, CAFO selectively refines
frequencies satisfying $U_{k,+}>T_t(\alpha)$.
After each refinement, the corresponding primal--dual
bounds and feasible combiner are updated, and the
full-frequency extrema
$L_+=\max_k L_{k,+}$ and $U_+=\max_k U_{k,+}$
are recomputed. The best feasible primal and dual
iterates are retained so that refinement does not
increase an upper bound or decrease a lower bound
at the same geometry.

Refinement stops when the acceptance decision is resolved
or the prescribed finite budget is exhausted. A trial is
accepted only if $U_+\le T_t(\alpha)$; otherwise, the
step size is reduced. Upon acceptance, CAFO retains
the trial caches, including the feasible combiners
that produced the accepted upper bound. If no trial
is accepted, the current geometry and its caches
are retained and the trust-region radius is reduced.

Each outer iteration solves the position-update QP
at most once. The working set $\mathcal A_t$, the
computed direction $\mathbit d_t$, and the
current-position lower bound $L_t$ remain fixed
throughout backtracking. A frequency outside
$\mathcal A_t$ can affect trial acceptance through
its bounds, but it is not added to the current QP.
The working set is reconstructed at the beginning
of the next outer iteration.

Proposition~2 in Appendix~\ref{app:cafo_certification}
establishes sufficient decrease and feasible combiner
recovery. Algorithm~\ref{alg:cafo} summarizes the procedure.

\begin{algorithm}[!t]
\caption{Certified Active-Frequency Optimization (CAFO)}
\label{alg:cafo}
\small
\begin{algorithmic}[1]

\Require Feasible initial geometries, design scenarios
         $\mathcal D$, outer iteration limit $T$,
         finite inner refinement budgets and tolerances,
         $\rho_0>0$, $\mu_t>0$,
         $0<\beta_\rho<1$,
         $0<\alpha_{\min}\le1$, and $0<c_a<1$.

\Ensure Selected geometry $\mathbit x^\star$ and feasible
        combiners $\{\mathbit w_k^\star\}_{k=1}^{K}$.

\State $U_{\mathrm{best}}\gets+\infty$.

\For{each initial geometry $\mathbit x^{(0)}$}

    \State Initialize $\rho_0$ and feasible primal--dual caches.

    \For{$t=0,\ldots,T-1$}

        \State Update all current-position bounds and form
               $\mathcal A_t$ using
               \eqref{eq:cafo_active_set}.

        \State Refine the inner solutions for
               $k\in\mathcal A_t$ within the prescribed
               budgets; update the current-position caches
               and construct the local models.

        \State $L_t\gets\max_k L_k(\mathbit x^{(t)})$.

        \State Solve \eqref{prob:cafo_position_qp} once
               for $\mathbit d_t$.

        \State $\mathrm{accepted}\gets\mathrm{false}$,
               $\alpha\gets0$.

        \If{the QP succeeds}
            \State $\Delta_t\gets
                   m_t(\mathbit0)-m_t(\mathbit d_t)$.
            \If{$\Delta_t>0$}
                \State $\alpha\gets1$.
            \EndIf
        \EndIf

        \While{$\alpha>0$ and $\alpha\ge\alpha_{\min}$}

            \State Keep $\mathcal A_t$, $\mathbit d_t$,
                   and $L_t$ fixed.

            \State $\mathbit x^+\gets
                   \mathbit x^{(t)}+\alpha\mathbit d_t$.

            \If{$\mathbit x^+$ is infeasible}
                \State $\alpha\gets\alpha/2$.
                \State \textbf{continue}.
            \EndIf

            \State Construct feasible trial caches and
                   evaluate $L_{k,+}$ and $U_{k,+}$
                   for every $k=1,\ldots,K$.

            \State $L_+\gets\max_k L_{k,+}$,
                   $U_+\gets\max_k U_{k,+}$.

            \State $T_t(\alpha)\gets
                   L_t-c_a\alpha\Delta_t$.

            \While{$L_+\le T_t(\alpha)<U_+$
                   and an eligible frequency has remaining refinement budget}

                \State Select a frequency with
                       $U_{k,+}>T_t(\alpha)$
                       and remaining refinement budget.

                \State Refine its inner solution and
                       update its bounds and trial caches,
                       retaining the best feasible iterates.

                \State $L_+\gets\max_k L_{k,+}$,
                       $U_+\gets\max_k U_{k,+}$.

            \EndWhile

            \If{$U_+\le T_t(\alpha)$}

                \State $\mathbit x^{(t+1)}
                       \gets\mathbit x^+$;
                       retain the trial caches.

                \State $\rho_{t+1}\gets\rho_t$.

                \State $\mathrm{accepted}
                       \gets\mathrm{true}$.

                \State \textbf{break}.

            \EndIf

            \State $\alpha\gets\alpha/2$.

        \EndWhile

        \If{$\mathrm{accepted}=\mathrm{false}$}

            \State $\mathbit x^{(t+1)}
                   \gets\mathbit x^{(t)}$;
                   retain the current-position caches.

            \State $\rho_{t+1}\gets\beta_\rho\rho_t$.

        \EndIf

    \EndFor

    \State Evaluate $U_{\mathrm{end}}$ for the retained
           combiner bank over all sampled frequencies
           and scenarios in $\mathcal D$.

    \If{$U_{\mathrm{end}}<U_{\mathrm{best}}$}

        \State $U_{\mathrm{best}}\gets U_{\mathrm{end}}$.

        \State Retain $\mathbit x^{(T)}$ and its
               combiners as $\mathbit x^\star$
               and $\{\mathbit w_k^\star\}_{k=1}^{K}$.

    \EndIf

\EndFor

\end{algorithmic}
\end{algorithm}

\subsection{Computational Complexity}
\label{subsec:complexity}

We analyze the serial arithmetic complexity of CAFO
using dense matrix operations. Let
$a_t=|\mathcal A_t|$ denote the working-set size at
outer iteration $t$, and let $b_t$ denote the number
of attempted trial steps during backtracking,
including those rejected by the geometric feasibility
check. Each outer iteration attempts at most one
position-update QP. Inner and outer iteration counts
are retained explicitly because they depend on the
channel realization and the prescribed tolerances.

\subsubsection{Bound Evaluation and Inner Refinement}

At a given geometry and frequency, generating the
desired channel and the $N_d$ jamming-channel scenarios
requires
$\mathcal O(ML_s+MN_dL_j)$ operations.
For a feasible dual vector $\mathbit q_k$,
forming the weighted covariance matrix requires
$\mathcal O(N_dM^2)$ operations. The corresponding
dual value and MVDR combiner are obtained by solving
an $M$-dimensional linear system, with a dense
factorization cost of $\mathcal O(M^3)$.

For a feasible combiner, the primal upper bound is
evaluated as
\begin{equation}
\begin{aligned}
U_k
={}&P_j\max_{1\le i\le N_d}
\left|
\bar{\mathbit w}_k^{\mathrm H}
\mathbit h_{j,k}^{(i)}
\right|^2
+
\sigma^2\|\bar{\mathbit w}_k\|_2^2,
\end{aligned}
\label{eq:complexity_primal_bound}
\end{equation}
where $\mathbit h_{j,k}^{(i)}$ denotes the jamming
channel under the $i$th design scenario.
This evaluation costs $\mathcal O(MN_d)$ operations.
Define
\begin{equation}
C_{\mathrm b}
=
ML_s+MN_dL_j+N_dM^2+M^3.
\label{eq:complexity_bound_cost}
\end{equation}
A full-frequency bound evaluation therefore costs
$\mathcal O(KC_{\mathrm b})$.

The inner problems are refined using projected
gradient ascent on the dual simplex with backtracking.
At a fixed geometry, the channel vectors are reused.
Each dual objective and gradient evaluation costs
$\mathcal O(M^3+N_dM^2)$, while a sorting-based
simplex projection costs $\mathcal O(N_d\log N_d)$.
Define
\begin{equation}
C_{\mathrm d}
=
M^3+N_dM^2+N_d\log N_d.
\label{eq:complexity_dual_cost}
\end{equation}
An inner solve with $I_{\mathrm{in}}$ iterations
and at most $B_{\mathrm{in}}$ backtracking trials
per iteration requires
\begin{equation}
\mathcal O\!\left(
(1+I_{\mathrm{in}}B_{\mathrm{in}})
C_{\mathrm d}
\right)
\end{equation}
operations, excluding channel generation.

\subsubsection{Position Update}

The position gradient is evaluated by exploiting
the fact that moving one antenna changes only the
corresponding channel entry. Once the combiner is
available, evaluating all position derivatives at
one frequency requires
$\mathcal O(ML_s+MN_dL_j+MN_d)$ additional operations.
Allowing the combiner to be recomputed gives the
conservative bound
$\mathcal O(a_tC_{\mathrm b})$
for constructing the gradients over the working set.

The position-update QP has $n=2M+1$ real variables.
After combining the box and trust-region constraints
into coordinate bounds, the number of linear
inequalities is
\begin{equation}
n_{\mathrm c,t}
=
a_t+\frac{M(M-1)}{2}+4M.
\label{eq:complexity_constraint_count}
\end{equation}
For a dense interior-point implementation that
eliminates the inequality slack variables, a
conservative arithmetic estimate is
$\mathcal O(Q_t)$, where
\begin{equation}
Q_t
=
I_{\mathrm{qp},t}
\left(n^3+n_{\mathrm c,t}n^2\right),
\label{eq:complexity_qp_cost}
\end{equation}
and $I_{\mathrm{qp},t}$ denotes the number of
internal QP iterations. This estimate does not
exploit sparsity in the spacing constraints.

\subsubsection{Overall Complexity}

Let $D_t$ denote the total number of additional
dual evaluation and projection steps used for
inner refinement at the current geometry and
all trial geometries in iteration $t$, including
inner backtracking. Initial bound evaluations
are excluded from $D_t$. When the full-frequency
extrema are maintained by direct scans, each
refinement update incurs an additional
$\mathcal O(K)$ cost. A conservative
per-iteration complexity bound is therefore
\begin{equation}
\begin{aligned}
\mathcal O\!\Big(
&(1+b_t)KC_{\mathrm b}
+D_t(C_{\mathrm d}+K)\\
&+a_tC_{\mathrm b}+Q_t
\Big).
\end{aligned}
\label{eq:complexity_outer_iteration}
\end{equation}
The four terms account for full-frequency bound
checks, selective inner refinement and bound
maintenance, position-gradient construction,
and the single position-update QP, respectively.
The bound also covers geometric feasibility
checks for rejected trial steps.
Reusing the bounds cached at the current
geometry can reduce the first term.

After the outer iterations, Algorithm~\ref{alg:cafo}
evaluates the retained combiner bank without
performing additional inner optimization.
With the final channel vectors cached, this
evaluation costs $\mathcal O(KMN_d)$.
For one initial geometry and $T$ outer iterations,
the overall complexity is bounded by
\begin{equation}
\begin{aligned}
\mathcal O\!\Bigg(
&KC_{\mathrm b}+KMN_d\\
&+\sum_{t=0}^{T-1}
\Big[
(1+b_t)KC_{\mathrm b}
+D_t(C_{\mathrm d}+K)\\
&\hspace{32mm}
+a_tC_{\mathrm b}+Q_t
\Big]
\Bigg).
\end{aligned}
\label{eq:complexity_total}
\end{equation}
For multiple initial geometries, the costs
are summed over all starts.

For comparison, an all-frequency method that
solves every inner problem at the current
and trial geometries incurs an inner
optimization cost of approximately
\begin{equation}
\mathcal O\!\left(
(1+b_t)K\bar n_{\mathrm d}C_{\mathrm d}
\right)
\end{equation}
at a matched number of trial evaluations,
where $\bar n_{\mathrm d}$ is the average
number of dual evaluation and projection
steps per inner solve.

CAFO reduces repeated inner optimization
through selective refinement. A smaller
working set also reduces gradient computation
and the number of frequency constraints
in the QP. However, full-frequency bound
checks are retained. The computational
savings therefore depend on the realized
working-set sizes and refinement effort;
a lower worst-case asymptotic complexity
order than the all-frequency method is
not guaranteed.

\section{Numerical Results}\label{sec:numerical_results}

We evaluate how the choice of antenna positions affects the worst-case
output SINR across the band as the bandwidth, jamming power, and DOA
uncertainty vary. We then compare CAFO with the all-frequency SQP
benchmark in terms of reception performance and design time, and
examine the computational savings from frequency screening and
bound-based position updates.

\subsection{Simulation Setup}
\label{subsec:num_setup}

We consider a single-user uplink with one desired transmitter,
one jammer, and a receiver equipped with $M=4$ movable antennas.
The receive antennas move within a common square region of
side length $A=0.28$~m ($A/\lambda_c \approx 1.54$), where
$\lambda_c=c/f_c$ is the wavelength at $f_c=1.65$~GHz.
The minimum inter-antenna spacing is $d_{\min}=\lambda_c/2$.
For an operating bandwidth $B>0$, we consider $K=64$ uniformly
spaced frequencies over $[f_c-B/2,f_c+B/2]$, including both
band edges. All frequencies share the same antenna positions,
while each frequency has its own receive combiner.

The desired signal and the jamming signal each arrive over
three propagation paths. The path contributions from each
source are added coherently at each antenna and frequency.
The receiver knows the desired channel and the gains and
delays of the jamming paths. Unless otherwise specified,
each jamming-path DOA has a bounded estimation error with
half-width $\Delta=5^\circ$. A joint DOA error scenario
specifies one angular offset per jamming path, with the same
offsets applied across the band. The jamming-path delays
span $50$~ns. The desired source power is $P_s=1$, and the
noise variance at each receive antenna is $\sigma^2=0.4$.
The bandwidth sweep and the ablation study use $P_j=100$,
corresponding to a source J/S of
$10\log_{10}(P_j/P_s)=20$~dB.

We compare CAFO with five baseline schemes.
Fixed-UPA-Nominal and Fixed-UPA-Robust use a fixed uniform
planar array with nominal and robust receive combiners,
respectively. The nominal combiners use the estimated
jamming-path DOAs, whereas the robust combiners account
for the joint DOA error scenarios. MA-Nominal optimizes
the antenna positions over all sampled frequencies and
designs the corresponding combiners using only the
estimated DOAs. Center-MA-Robust optimizes the antenna
positions at $f_c$ under DOA uncertainty. With these
positions fixed, it then designs a separate robust
combiner at every sampled frequency. Full-Frequency
Robust MA optimizes the common antenna positions under
DOA uncertainty using all sampled frequencies in each
position-update subproblem. CAFO uses frequency screening
to reduce the position-update working set, while retaining
all sampled frequencies in the trial acceptance test.

For the bandwidth sweep and the ablation study, we use
$100$ channel realizations. The nominal path angles and
delays remain fixed, while the phases of the nondominant
path gains are drawn independently for each realization.
The robust design uses $48$ joint DOA error scenarios.
Each design is evaluated on a separate audit set containing
independently drawn angular offsets and all joint angular
corners. For each realization, the joint worst-case SINR
is the minimum output SINR over all sampled frequencies
and audit scenarios. We average these per-realization
values in dB to obtain the mean joint worst-case SINR.
The empirical reception success rate is the fraction of
tested realizations whose joint worst-case SINR is at
least $0$~dB.

\subsection{Effect of Full-Band Antenna Position Optimization}
\label{subsec:num_fullband}

\begin{figure*}[!t]
    \centering
    \includegraphics[width=0.88\textwidth]
        {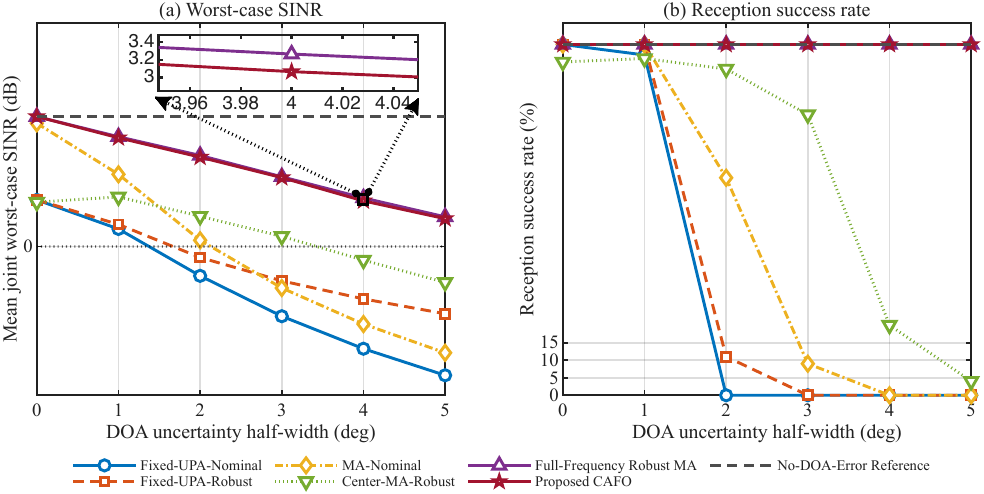}
    \caption{Robustness to DOA uncertainty.
    (a) Mean joint worst-case SINR versus DOA uncertainty
    half-width.
    (b) Reception success rate versus DOA uncertainty
    half-width at a $0$-dB SINR threshold.}
    \label{fig:doa_robustness}
\end{figure*}

\begin{figure*}[!t]
    \centering
    \includegraphics[width=0.9\textwidth]
    {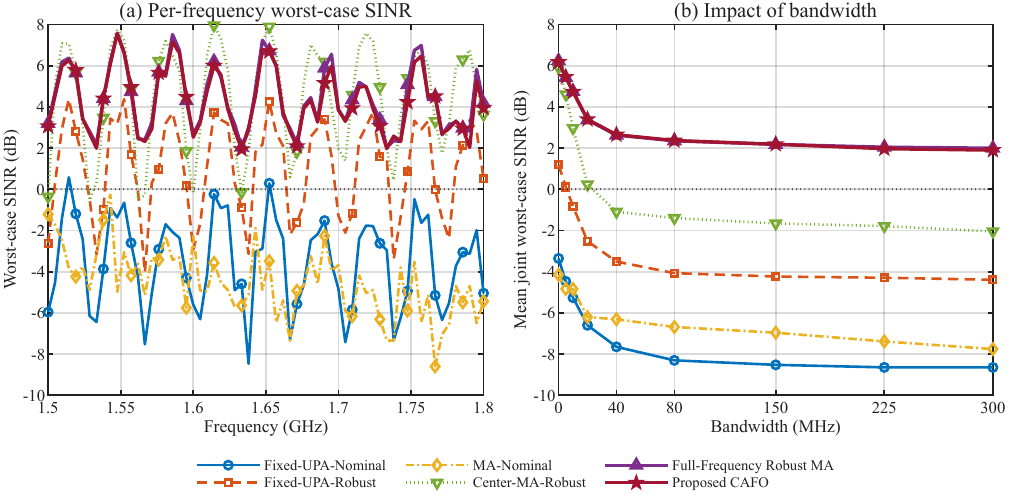}
    \caption{Wideband reception performance.
    (a) Per-frequency worst-case SINR over a $300$-MHz band 
    for a representative channel realization.
    (b) Mean joint worst-case SINR versus operating bandwidth 
    with a fixed jamming path delay span of $50$~ns.}
    \label{fig:num_fullband_sinr}
\end{figure*}

Fig.~\ref{fig:doa_robustness}(a) shows the mean joint
worst-case SINR versus the DOA uncertainty half-width.
As the uncertainty increases, reception performance
generally deteriorates because the receiver must
accommodate a wider range of jamming-path directions.
Robust combining improves the performance of the
fixed array relative to nominal combining. However,
the additional benefit of antenna movement depends
on how the positions are selected: MA-Nominal
experiences substantial degradation as the uncertainty
increases, indicating that positions optimized using
only nominal DOAs may provide insufficient protection
against angular errors. Full-Frequency Robust MA
and CAFO achieve higher worst-case SINRs than the
other tested schemes, with CAFO closely following
the full-frequency benchmark.

Fig.~\ref{fig:doa_robustness}(b) reports the empirical
reception success rate at a $0$-dB SINR threshold.
Full-Frequency Robust MA and CAFO satisfy this
threshold in all tested realizations over the
considered uncertainty range. In contrast, the
success rates of the nominal designs and the
other robust baselines decrease as the uncertainty
grows. These results support jointly accounting
for DOA uncertainty and frequency-dependent
interference when selecting the common antenna
geometry. They also show that CAFO preserves
performance close to the full-frequency benchmark
under the tested conditions.

Fig.~\ref{fig:num_fullband_sinr}(a) shows the worst-case SINR 
over the audit DOA scenarios at each of the 64 frequency points.
The minimum SINR across these frequencies determines the 
joint worst-case SINR for the considered channel realization.
Although Center-MA-Robust achieves an SINR of nearly $8$~dB 
at $1.615$~GHz, its SINR drops to approximately $-0.5$~dB 
at $1.529$~GHz. In contrast, Full-Frequency Robust MA and CAFO 
achieve minimum SINRs of approximately $2.0$ and $1.9$~dB, 
respectively, yielding improvements of about $2.5$ and 
$2.4$~dB over Center-MA-Robust. These results show that a 
higher SINR at individual frequencies does not necessarily 
lead to better worst-case reception performance over the 
entire band. Moreover, the worst-case frequency of 
Center-MA-Robust lies within the band rather than at its 
center or edges, highlighting the limitation of evaluating 
only a few predefined frequencies.

Fig.~\ref{fig:num_fullband_sinr}(b) shows the mean joint 
worst-case SINR versus operating bandwidth. At $B=40$~MHz, 
Full-Frequency Robust MA achieves approximately $2.6$~dB, 
compared with $-1.1$~dB for Center-MA-Robust. As the bandwidth 
increases to $300$~MHz, the corresponding SINRs decrease 
to approximately $2.0$ and $-2.0$~dB, respectively. The 
performance gap increases from $3.7$ to $4.0$~dB. This is 
because a larger bandwidth increases the variation in 
relative phases among jamming paths with different delays. 
Consequently, antenna positions optimized at the center 
frequency may not provide effective interference suppression 
at other frequencies. CAFO achieves performance close to 
that of Full-Frequency Robust MA across all tested bandwidths, 
demonstrating the effectiveness of frequency screening for 
wideband robust antenna position optimization.

\subsection{Effect of Jamming Power}
\label{subsec:num_js}

\begin{figure*}[!t]
    \centering
    \includegraphics[width=0.88\textwidth]
    {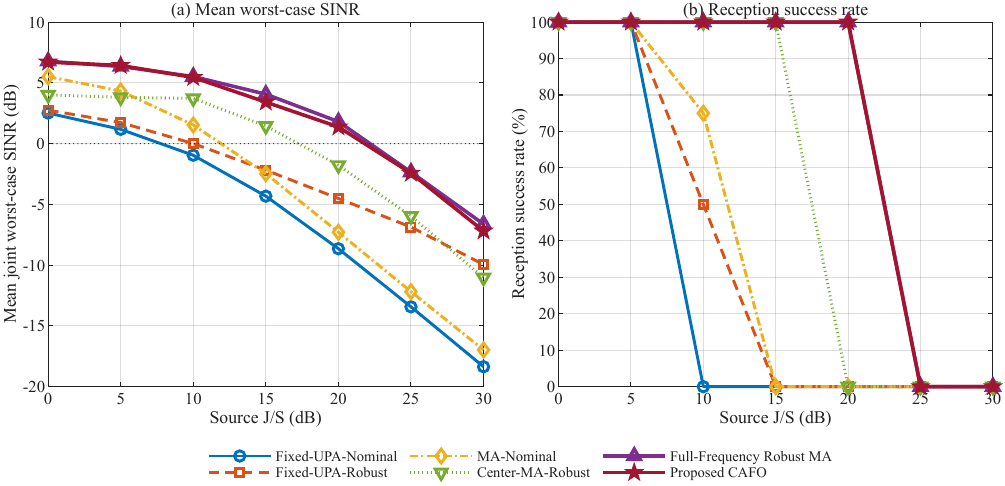}
    \caption{Effect of the source jamming-to-signal power ratio
    (J/S) on (a) the mean joint worst-case SINR and
    (b) the empirical reception success rate at a $0$-dB
    SINR threshold.}
    \label{fig:num_js}
\end{figure*}
\begin{figure*}[!t]
    \centering
    \includegraphics[width=0.88\textwidth]
    {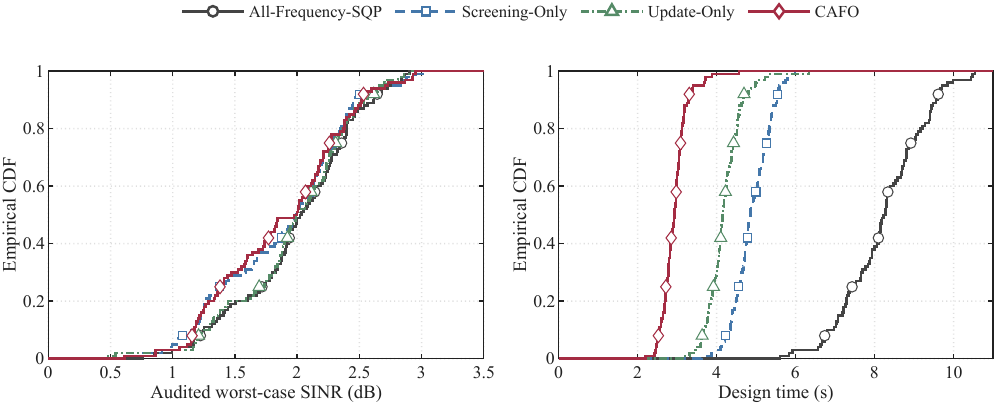}
    \caption{Empirical cumulative distribution functions of
    (a) the audited joint worst-case SINR and (b) the design
    time per channel realization. All-Frequency-SQP is the
    solver used for the Full-Frequency Robust MA benchmark.}
    \label{fig:num_ablation}
\end{figure*}

Fig.~\ref{fig:num_js}(a) shows the mean joint worst-case SINR 
versus source J/S. As the J/S increases, the SINR decreases 
for all schemes, while CAFO consistently achieves performance 
close to Full-Frequency Robust MA. At a J/S of $15$~dB, CAFO 
and Center-MA-Robust achieve SINRs of approximately $3.4$ 
and $1.4$~dB, respectively. At $20$~dB, the corresponding 
SINRs decrease to approximately $1.4$ and $-1.8$~dB, while 
Full-Frequency Robust MA achieves approximately $1.8$~dB. 
The $3.2$-dB SINR gain of CAFO over Center-MA-Robust 
demonstrates the benefit of full-band antenna position 
optimization under strong jamming.

Fig.~\ref{fig:num_js}(b) shows the reception success rate 
versus source J/S. At a J/S of $15$~dB, Center-MA-Robust, 
Full-Frequency Robust MA, and CAFO achieve a $100\%$ 
success rate. At $20$~dB, both full-band schemes maintain 
a $100\%$ success rate, whereas none of the other four 
schemes meets the $0$-dB SINR threshold in any tested 
channel realization. At a J/S of $25$~dB, both full-band schemes achieve
mean joint worst-case SINRs of approximately $-2.4$~dB,
and their empirical reception success rates are zero. Among the tested J/S values, both CAFO and Full-Frequency Robust MA maintain successful 
reception in all channel realizations up to $20$~dB, 
which is $5$~dB higher than that of Center-MA-Robust.

\subsection{Ablation Study and Computational Cost}
\label{subsec:num_ablation}

To assess the contributions of the two CAFO mechanisms,
we compare All-Frequency-SQP, Screening-Only, Update-Only,
and CAFO. All-Frequency-SQP uses all sampled frequencies
in the position-update QP and applies numerical Armijo
acceptance. Screening-Only retains frequency screening
but uses numerical Armijo acceptance instead of the
certified bound-based test.Update-Only retains all sampled frequencies in the position-update QP and uses the certified bound-based
acceptance test. CAFO combines frequency screening
with certified acceptance.

Fig.~\ref{fig:num_ablation}(a) compares the distributions of 
the joint worst-case SINR for the four methods over the 
tested channel realizations. The median SINRs of 
All-Frequency-SQP and CAFO are approximately $2.03$ and 
$1.99$~dB, respectively. The full-band reception performance 
is determined by the worst-case frequency. These results 
indicate that concentrating accurate inner solves on 
potential bottleneck frequencies can achieve reception 
performance close to the full-frequency baseline under 
the tested conditions. The difference between the two 
methods mainly lies in the SINR margin. For example, CAFO 
has a slightly higher proportion of channel realizations 
with a joint worst-case SINR below $1.5$~dB. Nevertheless, 
both methods meet the $0$-dB reception threshold in all 
tested channel realizations.

Fig.~\ref{fig:num_ablation}(b) shows the computational 
savings of the two mechanisms in antenna position 
optimization. Frequency screening reduces the number of 
frequencies that require accurate inner solves at each 
position update. This reduces the median design time from 
$8.3$ to $4.9$~s. The bound-based position update uses 
available bounds to determine whether a trial position 
satisfies the descent condition. This mechanism alone 
reduces the median design time to $4.2$~s. CAFO combines 
both mechanisms and further reduces the median design 
time to $2.9$~s. This result shows that frequency screening 
provides additional computational savings beyond those 
achieved by the bound-based position update alone. 
Compared with All-Frequency-SQP, CAFO reduces the median 
design time by approximately $65\%$. The corresponding 
loss in the median joint worst-case SINR is only 
$0.04$~dB.

\section{Conclusion}
	\label{sec:conclusion}
        
       This paper investigated robust wideband MA reception under
bounded jamming-path DOA errors by jointly optimizing a
common antenna geometry and frequency-specific receive
combiners. The proposed CAFO algorithm uses primal--dual
bounds for frequency screening and certified position
updates. Simulations show that accounting for DOA uncertainty
and optimizing antenna positions across the band improve
worst-case reception performance over nominal and
center-frequency designs, respectively. CAFO achieves
performance comparable to all-frequency SQP while reducing
the median design time by approximately 65\%.
Future work will consider multiuser reception with multiple
interferers and imperfect desired-signal CSI.

\appendices

\section{}

\label{app:frequency_decomposition}

For any fixed feasible MA geometry $\mathbit P$, define
\begin{equation}
    G_k(\mathbit w_k;\mathbit P)
    =
    \max_{1\le i\le N_d}
    J_{k,i}(\mathbit P,\mathbit w_k).
\end{equation}
According to \eqref{eq:frequency_value_function},
\begin{equation}
    v_k(\mathbit P)
    =
    \min_{\mathbit w_k\in\mathcal W_k(\mathbit P)}
    G_k(\mathbit w_k;\mathbit P).
\end{equation}

For any feasible collection
$\{\mathbit w_k\}_{k=1}^{K}$, we have
$G_k(\mathbit w_k;\mathbit P)\ge v_k(\mathbit P)$
for every $k$. Consequently,
\begin{equation}
\begin{aligned}
    &\min_{\{\mathbit w_k\in\mathcal W_k(\mathbit P)\}}
    \max_k G_k(\mathbit w_k;\mathbit P)\\
    &\qquad\ge
    \max_k v_k(\mathbit P).
\end{aligned}
\label{eq:app_freq_lower}
\end{equation}

Conversely, let
$\mathbit w_k^\star\in
\arg\min_{\mathbit w_k\in\mathcal W_k(\mathbit P)}
G_k(\mathbit w_k;\mathbit P)$
denote an optimal combining vector for frequency
$f_k$. Such a minimizer exists since
$\mathbit h_{s,k}(\mathbit P)\neq\mathbit 0$
and the noise covariance is positive definite.

Since the combining constraints are independent
across frequency samples, the joint feasible set
satisfies
\begin{equation}
    \mathcal W(\mathbit P)
    =
    \prod_{k=1}^{K}\mathcal W_k(\mathbit P).
\end{equation}
Therefore, the collection
$\{\mathbit w_k^\star\}_{k=1}^{K}$
is jointly feasible, yielding
\begin{equation}
\begin{aligned}
    &\min_{\{\mathbit w_k\in\mathcal W_k(\mathbit P)\}}
    \max_k G_k(\mathbit w_k;\mathbit P)\\
    &\qquad\le
    \max_k G_k(\mathbit w_k^\star;\mathbit P)\\
    &\qquad=
    \max_k v_k(\mathbit P).
\end{aligned}
\label{eq:app_freq_upper}
\end{equation}

Combining \eqref{eq:app_freq_lower} and
\eqref{eq:app_freq_upper} establishes
\eqref{eq:frequency_decomposition}.
\hfill\IEEEQED

\section{}
\label{app:strong_duality}

For any fixed feasible MA geometry $\mathbit P$ and
frequency $f_k$, consider the epigraph formulation
in \eqref{prob:robust_combining}. Since
$\mathbit R_{k,i}(\mathbit P)\succ\mathbit 0$,
the problem is convex. Moreover, for
$\mathbit h_{s,k}(\mathbit P)\neq\mathbit 0$,
choosing
$\mathbit w_{k,0}=
\mathbit h_{s,k}(\mathbit P)/
\|\mathbit h_{s,k}(\mathbit P)\|_2^2$
and
$t_{k,0}>
\max_i J_{k,i}(\mathbit P,\mathbit w_{k,0})$
yields a strictly feasible point.
Hence, Slater's condition holds.

For notational simplicity, the dependence on
$\mathbit P$ is omitted in the following derivation.
We introduce nonnegative multipliers $q_{k,i}\geq 0$ for the scenario constraints and retain the distortionless constraint in the feasible set. The resulting Lagrangian is
\begin{equation}
\begin{aligned}
\mathcal L_k(\mathbit w_k,t_k,\mathbit q_k)
={}&
\left(1-\sum_{i=1}^{N_d}q_{k,i}\right)t_k\\
&+\mathbit w_k^{\mathrm H}
\left(\sum_{i=1}^{N_d}
q_{k,i}\mathbit R_{k,i}\right)
\mathbit w_k.
\end{aligned}
\label{eq:app_b_lagrangian}
\end{equation}

Minimization over $t_k\in\mathbb R$ yields a
finite dual function only if
$\sum_iq_{k,i}=1$. Together with
$q_{k,i}\geq0$, this gives the simplex
$\mathcal Q$ in \eqref{eq:dual_simplex}.
Consequently, for any $\mathbit q_k\in\mathcal Q$,
the dual function is
\begin{equation}
\begin{aligned}
\phi_k(\mathbit P,\mathbit q_k)
=
\min_{\mathbit w_k}\quad&
\mathbit w_k^{\mathrm H}
\mathbit R_k(\mathbit P,\mathbit q_k)
\mathbit w_k\\
\mathrm{s.t.}\quad&
\mathbit w_k^{\mathrm H}
\mathbit h_{s,k}(\mathbit P)=1.
\end{aligned}
\label{eq:app_b_dual_function}
\end{equation}

Since $\mathbit R_k(\mathbit P,\mathbit q_k)
\succ\mathbit 0$, the Cauchy--Schwarz
inequality gives
\begin{equation}
\begin{aligned}
1
={}&
\left|
\mathbit w_k^{\mathrm H}
\mathbit h_{s,k}
\right|^2\\
\leq{}&
\left(
\mathbit w_k^{\mathrm H}
\mathbit R_k
\mathbit w_k
\right)
\left(
\mathbit h_{s,k}^{\mathrm H}
\mathbit R_k^{-1}
\mathbit h_{s,k}
\right),
\end{aligned}
\label{eq:app_b_cs}
\end{equation}
where $\mathbit R_k=
\mathbit R_k(\mathbit P,\mathbit q_k)$.
Equality is attained by
\begin{equation}
\mathbit w_k(\mathbit P,\mathbit q_k)
=
\frac{
\mathbit R_k^{-1}\mathbit h_{s,k}
}{
\mathbit h_{s,k}^{\mathrm H}
\mathbit R_k^{-1}\mathbit h_{s,k}
}.
\label{eq:app_b_mvdr}
\end{equation}

Therefore,
\begin{equation}
\phi_k(\mathbit P,\mathbit q_k)
=
\frac{1}{
\mathbit h_{s,k}^{\mathrm H}
\mathbit R_k^{-1}
\mathbit h_{s,k}
}.
\label{eq:app_b_closed_form}
\end{equation}

By convexity and Slater's condition,
strong duality holds. Thus,
\begin{equation}
\begin{aligned}
v_k(\mathbit P)
&=
\min_{\mathbit w_k\in\mathcal W_k(\mathbit P)}
\max_i J_{k,i}(\mathbit P,\mathbit w_k)\\
&=
\max_{\mathbit q_k\in\mathcal Q}
\phi_k(\mathbit P,\mathbit q_k),
\end{aligned}
\label{eq:app_b_strong_duality}
\end{equation}
which establishes
\eqref{eq:robust_dual_equivalence}.

Finally, let $\mathbit q_k^\star$ and
$\mathbit w_k^{\mathrm p}$ be optimal dual
and primal solutions, respectively.
By strong duality,
\begin{equation}
\begin{aligned}
v_k(\mathbit P)
&=\min_{\mathbit w_k\in\mathcal W_k(\mathbit P)}
\sum_i q_{k,i}^\star J_{k,i}
(\mathbit P,\mathbit w_k)\\
&\le \sum_i q_{k,i}^\star J_{k,i}
(\mathbit P,\mathbit w_k^{\mathrm p})\\
&\le \max_i J_{k,i}
(\mathbit P,\mathbit w_k^{\mathrm p})\\
&=v_k(\mathbit P).
\end{aligned}
\label{eq:app_b_kkt_chain}
\end{equation}
Hence, all inequalities hold with equality.
Since $\mathbit R_k(\mathbit P,\mathbit q_k^\star)
\succ\mathbit 0$, the weighted combining
problem has a unique minimizer, yielding
\begin{equation}
\mathbit w_k^{\mathrm p}
=
\mathbit w_k(\mathbit P,\mathbit q_k^\star)
\triangleq \mathbit w_k^\star.
\end{equation}

Moreover, equality in
\eqref{eq:app_b_kkt_chain}, together with
primal and dual feasibility, implies
\begin{equation}
q_{k,i}^\star
\left[
J_{k,i}(\mathbit P,\mathbit w_k^\star)
-v_k(\mathbit P)
\right]=0,\quad\forall i.
\end{equation}
The stationarity conditions follow from
$\sum_iq_{k,i}^\star=1$ and
\begin{equation}
\mathbit R_k(\mathbit P,\mathbit q_k^\star)
\mathbit w_k^\star
=
v_k(\mathbit P)\mathbit h_{s,k}(\mathbit P).
\end{equation}
Thus, the recovered solution satisfies
all KKT conditions and is globally optimal
for the convex robust combining subproblem.

\hfill\IEEEQED

\section{}
\label{app:cafo_certification}

This appendix establishes the mathematical properties
of the two key mechanisms in CAFO for the finite-scenario
robust optimization problem.

\subsection{Efficient Frequency Screening}

\noindent\textbf{Proposition 1 :}
For any feasible MA geometry $\mathbit P$, consider
feasible dual variables $\bar{\mathbit q}_k\in\mathcal Q$
and receive combiners
$\bar{\mathbit w}_k\in\mathcal W_k(\mathbit P)$.
Define
\begin{equation}
\begin{aligned}
L_k(\mathbit P)
&=\phi_k(\mathbit P,\bar{\mathbit q}_k),\\
U_k(\mathbit P)
&=\max_i
\bar{\mathbit w}_k^{\mathrm H}
\mathbit R_{k,i}(\mathbit P)
\bar{\mathbit w}_k.
\end{aligned}
\label{eq:app_c_frequency_bounds}
\end{equation}
Any frequency satisfying
$U_k(\mathbit P)<\max_j L_j(\mathbit P)$
cannot attain the full-band worst-case objective.

\begin{IEEEproof}
For any feasible $\bar{\mathbit q}_k$, weak
duality yields
\begin{equation}
\begin{aligned}
v_k(\mathbit P)
&=\min_{\mathbit w_k\in\mathcal W_k}
\max_i J_{k,i}(\mathbit P,\mathbit w_k)\\
&\ge
\min_{\mathbit w_k\in\mathcal W_k}
\sum_i\bar q_{k,i}
J_{k,i}(\mathbit P,\mathbit w_k)\\
&=L_k(\mathbit P).
\end{aligned}
\end{equation}
Primal feasibility further gives
$v_k(\mathbit P)\le U_k(\mathbit P)$.
Hence, if
$U_k(\mathbit P)<\max_jL_j(\mathbit P)$,
then
\begin{equation}
\begin{aligned}
v_k(\mathbit P)
&\le U_k(\mathbit P)
<\max_jL_j(\mathbit P)\\
&\le\max_jv_j(\mathbit P)
=V(\mathbit P).
\end{aligned}
\end{equation}
Therefore, frequency $k$ cannot be a
full-band bottleneck at $\mathbit P$.
\end{IEEEproof}

\subsection{Reliable Position Updates}

\noindent\textbf{Proposition 2 :}
Let $\mathbit P^{(t)}$ and $\mathbit P^+$ be
feasible MA geometries, and define
$L(\mathbit P)=\max_kL_k(\mathbit P)$ and
$U(\mathbit P)=\max_kU_k(\mathbit P)$.
For $\Delta_t>0$, $\alpha_t>0$, and
$c_a\in(0,1)$, if
\begin{equation}
U(\mathbit P^+)
\le L(\mathbit P^{(t)})
-c_a\alpha_t\Delta_t,
\label{eq:app_c_certified_condition}
\end{equation}
then
\begin{equation}
V(\mathbit P^+)
\le V(\mathbit P^{(t)})
-c_a\alpha_t\Delta_t
<V(\mathbit P^{(t)}).
\label{eq:app_c_certified_descent}
\end{equation}
Furthermore, feasible receive combiners can be
recovered without exact inner optimization.

\begin{IEEEproof}
From Proposition 1,
$L(\mathbit P)\le V(\mathbit P)\le U(\mathbit P)$.
Consequently,
\begin{equation}
\begin{aligned}
V(\mathbit P^+)
&\le U(\mathbit P^+)\\
&\le L(\mathbit P^{(t)})
-c_a\alpha_t\Delta_t\\
&\le V(\mathbit P^{(t)})
-c_a\alpha_t\Delta_t\\
&<V(\mathbit P^{(t)}).
\end{aligned}
\end{equation}

For a cached combiner $\widetilde{\mathbit w}_k$,
a feasible combiner at $\mathbit P^+$ can be
constructed as
\begin{equation}
\bar{\mathbit w}_k^+
=
\frac{\widetilde{\mathbit w}_k}
{\mathbit h_{s,k}^{\mathrm H}(\mathbit P^+)
\widetilde{\mathbit w}_k},
\label{eq:app_c_combiner_recovery}
\end{equation}
provided that the denominator is nonzero.
Otherwise, for
$\mathbit h_{s,k}(\mathbit P^+)\neq\mathbit0$,
choose
$\bar{\mathbit w}_k^+
=\mathbit h_{s,k}(\mathbit P^+)/
\|\mathbit h_{s,k}(\mathbit P^+)\|_2^2$.

Both constructions satisfy
$(\bar{\mathbit w}_k^+)^{\mathrm H}
\mathbit h_{s,k}(\mathbit P^+)=1$.
When the candidate upper bounds are
constructed from these recovered combiners,
\begin{equation}
\begin{aligned}
&\max_{k,i}
J_{k,i}(\mathbit P^+,\bar{\mathbit w}_k^+)\\
&\qquad=U(\mathbit P^+)\\
&\qquad\le L(\mathbit P^{(t)})
-c_a\alpha_t\Delta_t.
\end{aligned}
\end{equation}
Thus, the recovered combiners satisfy the
distortionless constraints and the certified
full-band performance bound.
\end{IEEEproof}

\subsection{Impact of Inexact Inner Optimization}

Conventional full-frequency SQP evaluates trial
geometries using numerically obtained receive combiners.
When the inner solutions are feasible but inexact,
the evaluated objectives can be expressed as
\begin{equation}
\begin{aligned}
\widehat V_t
&=V(\mathbit P^{(t)})+e_t,\\
\widehat V_+
&=V(\mathbit P^+)+e_+,
\end{aligned}
\label{eq:app_c_evaluation_errors}
\end{equation}
where $e_t,e_+\ge0$ denote the inner optimization
errors at the current and candidate geometries.

Substituting these expressions into the numerical
Armijo condition yields
\begin{equation}
\begin{aligned}
V(\mathbit P^+)-V(\mathbit P^{(t)})
\le -c_a\alpha_t\Delta_t+e_t-e_+.
\end{aligned}
\label{eq:app_c_inexact_armijo}
\end{equation}

Therefore, the numerical acceptance decision depends
on the difference between the inner optimization
errors. When $e_+>e_t$, the condition becomes more
restrictive and may reject a trial satisfying the
exact sufficient-decrease condition. Conversely,
when $e_t>e_+$, numerical acceptance can be too
permissive.

The certified condition in
\eqref{eq:app_c_certified_condition}
guarantees sufficient decrease through valid
primal--dual bounds without requiring exact inner
solutions. Its conservatism is determined by the
current lower-bound gap and the trial upper-bound
gap. Selective refinement can tighten these bounds,
but the certificate alone does not guarantee
fewer rejected trials.

\bibliographystyle{IEEEtran}
\bibliography{references}
	
\end{document}